\documentclass[reprint,amsmath,amssymb,aps,prd,superscriptaddress,nofootinbib,floatfix]{revtex4-2}
\usepackage{graphicx,bm}
\usepackage[breaklinks=true,colorlinks=false]{hyperref}

\begin{document}

\title{Sensitivity of neutron-star bulk properties and the dense matter in their cores to the N$^3$LO coefficient $c_0$ of the cold quark-matter pressure}

\author{Shao-Peng Tang}
\affiliation{Key Laboratory of Dark Matter and Space Astronomy, Purple Mountain Observatory, Chinese Academy of Sciences, Nanjing 210033, China}
\author{Ming-Zhe Han}
\affiliation{Key Laboratory of Dark Matter and Space Astronomy, Purple Mountain Observatory, Chinese Academy of Sciences, Nanjing 210033, China}
\affiliation{Max-Planck-Institut f\"ur Gravitationsphysik (Albert-Einstein-Institut), Am M\"uhlenberg 1, D-14476 Potsdam-Golm, Germany}
\author{Yong-Jia Huang}
\affiliation{Key Laboratory of Dark Matter and Space Astronomy, Purple Mountain Observatory, Chinese Academy of Sciences, Nanjing 210033, China}
\author{Yi-Zhong Fan}
\email{yzfan@pmo.ac.cn}
\affiliation{Key Laboratory of Dark Matter and Space Astronomy, Purple Mountain Observatory, Chinese Academy of Sciences, Nanjing 210033, China}
\affiliation{School of Astronomy and Space Science, University of Science and Technology of China, Hefei, Anhui 230026, China}

\date{\today}

\begin{abstract}
The equation of state (EOS) of cold, massless three-flavor quark matter is now known through next-to-next-to-next-to-leading order (N$^3$LO) in the strong coupling $\alpha_s$, up to a single unknown constant $c_0$ that encodes the infrared-finite part of the four-loop vacuum diagrams of perturbative quantum chromodynamics (pQCD).
The impact of the finite four-loop contribution on neutron-star (NS) matter can be studied by treating $c_0$ as a free parameter.
Here we adopt five representative candidate values, $c_0=(-50.0,-40.85,-30.0,-23.0,-10.0)$, anchor the massless N$^3$LO pressure to the NS EOS at a matching chemical potential $\mu_{\rm match}(c_0)$ fixed by requiring a $25\%$ residual renormalization-scale uncertainty, and propagate each choice through a joint Bayesian inference of the dense-matter EOS built on multimessenger NS data, chiral effective field theory, and pQCD.
While the bulk properties of NSs are largely insensitive to these choices, the microscopic properties of the matter in their cores depend sensitively on $c_0$.
In particular, for $c_0\leq-30$, $\mu_{\rm match}$ is so high that the boundary condition can no longer exclude a stiff EOS in the cores of the heaviest stars.
In contrast, $c_0=-10$ disfavors stiff cores, and the squared sound speed at the central density of the maximum-mass configuration drops to $\sim0.06$.
\end{abstract}

\maketitle

\section{Introduction}\label{sec:intro}
The equation of state (EOS) of strongly interacting matter at zero temperature and baryon densities of a few times nuclear saturation ($n_{\rm s}\simeq0.16\,{\rm fm}^{-3}$) is the central unknown quantity in the interpretation of neutron-star (NS) observations.
Stellar masses and radii probe the pressure through the equations of hydrostatic equilibrium~\cite{1992ApJ...398..569L, 2001ApJ...550..426L}.
Calculations at low and high density provide two anchors for interpolating the EOS across the stellar interior~\cite{2014ApJ...789..127K}.
Near nuclear saturation, chiral effective field theory ($\chi$EFT) constrains the pressure of neutron-rich matter and quantifies its uncertainty~\cite{2019PhRvL.122d2501D, 2020PhRvL.125t2702D}.
At asymptotically high density, perturbative QCD (pQCD) provides a controlled expansion in the strong coupling $\alpha_s$, whose information can be transported down to NS densities either by connecting the inferred EOS to a high-density boundary~\cite{2025PhRvD.112j3023F, 2026ApJ..1002...40G, 2026arXiv260508584H, 2026arXiv260603707T} or through model-independent integral constraints derived from causality, stability, and thermodynamic consistency~\cite{2022PhRvL.128t2701K, 2023ApJ...950..107G, 2023SciBu..68..913H, 2024PhRvD.109d3052F, 2024ApJ...974..244T}.

The high-density anchor has recently moved considerably closer to completion.
Freedman and McLerran obtained the massless pressure through $\mathcal{O}(\alpha_s^2)$~\cite{1977PhRvD..16.1169F} (see also Refs.~\cite{1978PhRvD..17.2092B, 2010PhRvD..81j5021K}).
At $\mathcal{O}(\alpha_s^3)$, the leading logarithm~\cite{2018PhRvL.121t2701G}, the full soft contribution~\cite{2021PhRvL.127p2003G, 2021PhRvD.104g4015G}, and the mixed hard--soft contribution~\cite{2023PhRvL.131r1902G} are known.
The remaining coefficient in this expansion comes from the fully hard sector, which involves four-loop vacuum diagrams of dense QCD~\cite{2023PhRvL.131r1902G}.
The gauge dependence cancels in the sum of these diagrams, and numerical integration has been demonstrated for infrared-finite four-loop topologies~\cite{2024PhRvD.110i4033N, 2025PhRvL.135b1901K}.
The recent four-loop calculation of the cold QED pressure supplies a subset of the integrals that also enter QCD~\cite{2026arXiv261013873K}.
For three massless flavors, the finite hard contribution is parametrized by a single constant $c_0$ in the pressure of Ref.~\cite{2023PhRvL.131r1902G}.
Its value has not yet been determined, so its effect on NS matter can at present only be assessed by considering a range of values.

The value of $c_0$ matters when pQCD is used to infer the EOS at stellar densities.
Enforcing consistency with pQCD can soften the EOS in the cores of the heaviest stars~\cite{2023ApJ...950..107G, 2023SciBu..68..913H}.
The size of the effect on the maximum mass depends on how the EOS is continued above stellar densities~\cite{2024PhRvD.109d3052F, 2025PhRvD.112j3023F}.
The softening has motivated searches for deconfined cores using the polytropic index~\cite{2020NatPh..16..907A, 2023SciBu..68..913H} and the approach to conformal behavior~\cite{2023NatCo..14.8451A}.
Our previous inference marginalized over $c_0$ at a fixed matching chemical potential~\cite{2026arXiv260603707T}.
It turns out that the current multi-messenger data and the nuclear constraints are not tight enough to pin down the value of $c_0$, and the joint analysis result is dominated by the prior.
In view of such a fact, in this work we explicitly vary $c_0$ to investigate its impact on NS bulk properties and the state of matter in the cores of the heaviest stars.

We take a set of representative candidate values for $c_0$, propagate each of them through the Bayesian EOS-inference framework of our previous study~\cite{2026arXiv260603707T}, and map out how the resulting picture of NS matter responds.
The five values we take into account are $c_0=-50.0$, $-40.85$, $-30.0$, $-23.0$, and $-10.0$.
The two most negative choices explore the regime in which the four-loop term substantially lowers the pressure.\footnote{An exploratory estimate we made with the aid of AI suggested $c_0$ near $-40.85$. That is why we take it as one of the candidate values in this investigation.}
The intermediate choices, $-30$ and $-23$, approach the regime of smaller corrections.
In particular, $-23$ is the mode of the convergence estimate of \citet{2023PhRvL.131r1902G} and lies close to the zero of the N$^3$LO correction at the central scale.
The value $-10$ probes the other side of that zero, where the pressure exceeds its $\mathcal{O}(\alpha_s^2)$ value.
For each $c_0$ we do not impose a common matching point: instead, we fix $\mu_{\rm match}(c_0)$ by requiring that the residual sensitivity of the truncated pressure to the renormalization scale has fallen to $25\%$.

Our main results can be summarized as follows.
For $c_0=-23$ the inferred EOS closely resembles the one obtained with the wide $c_0$ prior in Ref.~\cite{2026arXiv260603707T}.
For $c_0=-10$ the picture changes qualitatively: the cores of the most massive stars become markedly softer, the squared sound speed at the central density $n_{\rm TOV}$ of the maximum-mass configuration falls to $\sim0.06$, the polytropic index there to $\sim0.2$, and the radius $R_{\rm TOV}$ of that configuration rises by about $0.4$--$0.6$\,km relative to the other runs, while this run has the lowest evidence of the scan.
For $c_0=(-50,-40.85,-30)$ the constraint weakens: both the bulk properties and the microscopic quantities at $n_{\rm TOV}$ approach those of a reference run without the pQCD boundary condition (w/o pQCD).

The paper is organized as follows.
Section~\ref{sec:framework} recalls the inference framework, the N$^3$LO boundary condition, and the definition of the matching criterion.
Section~\ref{sec:results} first compares how well the runs describe the data, then presents the bulk properties of NSs, the reconstructed EOS, and the microscopic quantities at the central density of the maximum-mass star, and closes with a discussion of the origin of the $c_0$ dependence.
Section~\ref{sec:summary} summarizes and outlines what a first-principles determination of $c_0$ will mean.
Appendix~\ref{app:hyper} shows that the GP hyperparameters are stable across the runs, and Appendix~\ref{app:fan} examines how the w/o pQCD results change when the NICER data set of Ref.~\cite{2024PhRvD.109d3052F} is used instead.

\section{Framework}\label{sec:framework}
The analysis is a direct descendant of Ref.~\cite{2026arXiv260603707T}, and we refer to that work for a complete account of the EOS representation, the likelihood, and the sampling strategy.
Here we recall only the ingredients needed to make the present scans self-contained, and we emphasize that the treatment of $c_0$ is new.

\subsection{Equation of state}
We describe dense matter through the squared sound speed $c_{\rm s}^2(n)$, parametrized by the logit variable
\begin{equation}
\phi\equiv-\ln\!\left(\frac{1}{c_{\rm s}^2}-1\right),\qquad
c_{\rm s}^2=\frac{1}{1+e^{-\phi}},
\label{eq:logit}
\end{equation}
which enforces causality and stability by construction. 
The EOS is assembled on a logarithmic grid from four contiguous segments joined by a shape-preserving PCHIP interpolation~\cite{1980SJNA...17..238F} of $\phi(\ln n)$.
The four segments are
(i) the SLy crust~\cite{2001A&A...380..151D} matched to a $\chi$EFT band based on the nuclear-matter calculations of Ref.~\cite{2019PhRvL.122d2501D}, with the matching density $n_{\rm EFT}/n_{\rm s}\in[1.1,1.8]$ and the index of one of 1000 realizations sampled as in Ref.~\cite{2026arXiv260603707T};
(ii) the NS-density window $n_{\rm EFT}\le n\le8\,n_{\rm s}$, described by a Gaussian process (GP)~\cite{2019PhRvD..99h4049L, 2020PhRvD.101f3007E} through a noncentered (whitening) transform \cite{2007StaSc..2200014P, 2026arXiv260603707T}, here with 36 nodes and four sampled hyperparameters ($\ell_{\rm GP}, \sigma^2_{\rm GP}, \bar c_{\rm s}^2, n_{\rm end}$);
(iii) the bridge $8\,n_{\rm s}\le n\le n_{\rm match}$, described by a compact boundary-constrained feed-forward neural network (NN);
and (iv) the pQCD region $n\ge n_{\rm match}$, where $\phi(n)$ is fixed by the theoretical $c_{\rm s}^2(n)$ of the boundary condition.
An optional Maxwell-type window with edges $n_{\rm PT}^{\rm lo}<n_{\rm PT}^{\rm hi}$ and mixing strength $\alpha_{\rm PT}$ can soften $c_{\rm s}^2$ in a finite density interval~\cite{2026arXiv260603707T}.
The upper edge of this window is drawn subject to $n_{\rm PT}^{\rm hi}\le\min(40\,n_{\rm s},\,n_{\rm match})$.

Feed-forward networks have previously been used to represent the EOS at stellar densities~\cite{2021ApJ...919...11H}.
Here the NN interpolates between two prescribed endpoints above the stellar regime, following Ref.~\cite{2026arXiv260603707T}.
The bridge is written as
\begin{equation}
\phi(x)=\phi_{\rm L}+(\phi_{\rm R}-\phi_{\rm L})\,x+x(1-x)\,\mathrm{MLP}(x),
\label{eq:nn}
\end{equation}
with $x=(\ln n-\ln8n_{\rm s})/(\ln n_{\rm match}-\ln8n_{\rm s})$, so that the left boundary condition is inherited from the last GP node and the right one, $\phi_{\rm R}={\rm logit}\,c_{\rm s}^2(n_{\rm match})$, is fixed by the pQCD boundary.
The multilayer perceptron has a single hidden layer of ten $\tanh$ neurons, and its weights and biases carry shape priors that favor smooth, well-ordered $\phi(x)$; the bridge therefore introduces only 31 parameters, which keeps the joint sampling tractable even though the bridge spans a very wide density interval.

\subsection{High-density boundary condition}
At $\mu_B=\mu_{\rm match}$ we require the pressure and the baryon density of the NS EOS to match those of massless three-flavor quark matter at N$^3$LO in pQCD~\cite{2023PhRvL.131r1902G}, whose pressure is
\begin{align}
\frac{p}{p_{\rm free}}&={}1-\frac{2\alpha_s}{\pi}
-3\left(\frac{\alpha_s}{\pi}\right)^{2}\Big[L+3\ln X+5.0021\Big]\nonumber\\
&+9\left(\frac{\alpha_s}{\pi}\right)^{3}\Big[\tfrac{11}{12}L^{2}+(-6.5968-3\ln X)L\nonumber\\
&+\Big(5.1342+\tfrac{2}{3}c_0-18.284\ln X-4.5\ln^{2}X\Big)\Big],
\label{eq:pn3lo}
\end{align}
with the density given by $n=\partial p/\partial\mu_B$ at fixed $X$.
Here $L\equiv\ln(3\alpha_s/\pi)$, $X\equiv3\bar\Lambda/(2\mu_B)$ is the renormalization-scale ratio, and $p_{\rm free}=\mu_B^4/(108\pi^2)$ is the pressure of a free gas of three massless quark flavors.
In all runs with a pQCD boundary condition, $X$ is a sampled parameter with a log-uniform prior on $[1/2,2]$.
We evolve $\alpha_s$ with the four-loop $\overline{\rm MS}$ beta function~\cite{1997PhLB..400..379V} from $\alpha_s(2\,{\rm GeV})=0.2994$~\cite{2008PhLB..667....1A}.
Previous NS EOS inferences using pQCD information (e.g., Refs.~\cite{2023ApJ...950..107G, 2023SciBu..68..913H}) included only part of the $\mathcal{O}(\alpha_s^3)$ pressure, whereas Eq.~\eqref{eq:pn3lo} contains all $\mathcal{O}(\alpha_s^3)$ contributions except the constant $c_0$, which is therefore its only unknown.

\subsection{Matching point from a truncation criterion}\label{sec:crit}
The choice of $\mu_{\rm match}$ is not arbitrary.
One way to assess the uncertainty of the truncated pressure is to vary the renormalization scale at fixed $\mu_B$.
Its relation to the uncertainty from missing orders has been studied for the dense-QCD pressure~\cite{2023JHEP...06..002G}.
We use this scale variation to define a common matching criterion through the relative scale uncertainty of Eq.~\eqref{eq:pn3lo},
\begin{equation}
\delta(c_0,\mu_B)\equiv
\frac{p_{\rm max}(\mu_B)-p_{\rm min}(\mu_B)}
     {p_{\rm max}(\mu_B)+p_{\rm min}(\mu_B)},
\label{eq:crit}
\end{equation}
with the maximum and minimum taken over $X\in[1/2,2]$ at fixed $c_0$.
We identify $\mu_{\rm crit}(c_0)$ as the smallest $\mu_B$ such that $\delta\le25\%$ at that $\mu_B$ and at every larger $\mu_B$ up to $5$\,GeV and set $\mu_{\rm match}=\mu_{\rm crit}$.
With this definition, a value of $c_0$ that makes the N$^3$LO term large, of either sign, pushes the matching point to higher density, so that the comparison between different $c_0$ is made at a comparable level of theoretical control rather than at a fixed density.
The resulting matching chemical potentials are $\mu_{\rm match}=(3.90,3.43,2.80,2.33,2.38)$\,GeV for $c_0=(-50.0,-40.85,-30.0,-23.0,-10.0)$, respectively.

\subsection{Likelihood and sampling}
For each draw of the EOS and boundary parameters we solve the Tolman--Oppenheimer--Volkoff equations~\cite{1939PhRv...55..364T, 1939PhRv...55..374O}.
The astrophysical likelihood combines the population-level maximum mass $M_{\rm max}$~\cite{2024PhRvD.109d3052F}, the GW170817 tidal-deformability information~\cite{2019PhRvX...9a1001A} through a random-forest surrogate of the marginal likelihood~\cite{2020MNRAS.499.5972H}, and the NICER mass--radius posteriors for PSR J0030+0451~\cite{2024ApJ...961...62V}, PSR J0740+6620~\cite{2024ApJ...974..294S}, PSR J0437$-$4715~\cite{2024ApJ...971L..20C}, and PSR J0614$-$3329~\cite{2025ApJ...995...60M}.
The boundary condition itself is imposed through two Gaussian penalties,
\begin{equation}
\ln\mathcal{L}_{\rm match}=-\frac{(n-n_{\rm th})^2}{2(\sigma_n n_{\rm th})^2}
-\frac{(p-p_{\rm th})^2}{2(\sigma_p p_{\rm th})^2},
\label{eq:match}
\end{equation}
with $\sigma_n=\sigma_p=0.01$ and the target values $p_{\rm th}$, $n_{\rm th}$ evaluated from Eq.~\eqref{eq:pn3lo} at $\mu_B=\mu_{\rm match}$ and at the sampled value of $X$.
Combinations of $c_0$ and $X$ for which Eq.~\eqref{eq:pn3lo} is unphysical where it is applied (non-positive pressure or density, or $c_{\rm s}^2\notin(0,1)$ for $\mu_B\in[\mu_{\rm match},1.5\,\mu_{\rm match}]$) are assigned zero prior volume.
Posteriors and evidences are obtained with \texttt{dynesty}~\cite{2020MNRAS.493.3132S}, using $N_{\rm live}=5000$ live points and a stopping criterion $\Delta\ln\mathcal{Z}<0.1$.

All five runs of the scan share the same EOS representation, the same EOS and GP priors, the same astrophysical likelihood, and the same sampling settings; they differ only in the fixed value of $c_0$ and in the corresponding $\mu_{\rm match}$.
As a reference we additionally perform a run without the pQCD boundary condition (hereafter w/o pQCD).
In this run $\ln\mathcal{L}_{\rm match}$ of Eq.~\eqref{eq:match} is dropped, and $c_0$, $\mu_{\rm match}$, and $X$ no longer enter.
The NN bridge of Eq.~\eqref{eq:nn} is retained, but its right end is placed at $100\,n_{\rm s}$, i.e., $n_{\rm match}$ is replaced by $100\,n_{\rm s}$ in the definition of $x$, and the squared sound speed at this point is sampled from a uniform prior on $[0.01,0.99]$ instead of being fixed by the pQCD boundary.
Above $100\,n_{\rm s}$, $c_{\rm s}^2$ is held constant at its value at $100\,n_{\rm s}$.
The optional Maxwell window, the priors of all other EOS parameters, the astrophysical likelihood, and the sampling settings are the same as in the fixed-$c_0$ runs.
This run shows what $\chi$EFT and the astrophysical data alone imply for dense matter.

\section{Results}\label{sec:results}
\begin{figure}
\centering
\includegraphics[width=\columnwidth]{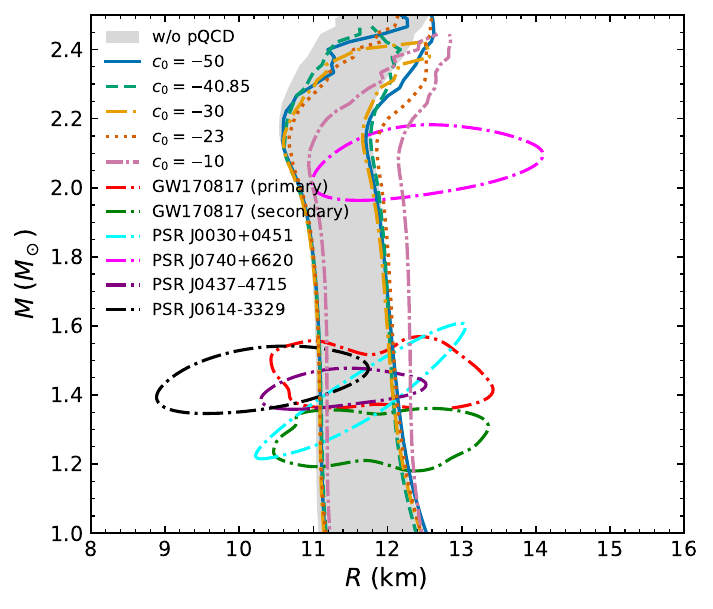}
\caption{Posterior mass--radius bands ($90\%$ credible intervals) for the five candidate values of $c_0$ and the w/o pQCD run, compared with the mass--radius measurements of PSR J0030+0451, PSR J0740+6620, PSR J0437$-$4715, and PSR J0614$-$3329, and with the component mass--radius constraints from GW170817~\cite{2018PhRvL.121p1101A}. All runs accommodate the data comfortably. Only the $c_0=-10$ band (dash-dotted, light purple) is visibly displaced towards larger radii.}
\label{fig:mr}
\end{figure}

\begin{figure}
\centering
\includegraphics[width=\columnwidth]{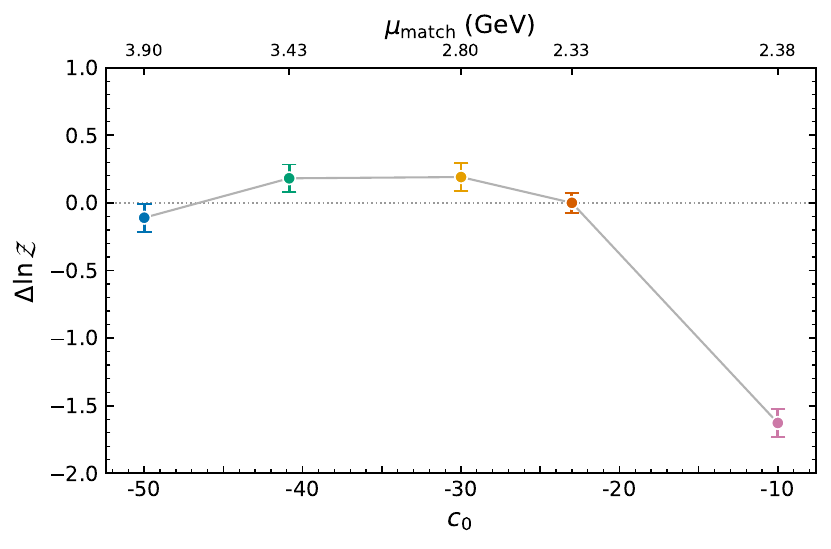}
\caption{The evidence offset $\Delta\ln\mathcal{Z}$ of the five fixed-$c_0$ runs with respect to the $c_0=-23$ run; negative values indicate a lower evidence. Error bars are $1\sigma$ intervals.}
\label{fig:trend}
\end{figure}

We first check how well the different runs describe the data.
Figure~\ref{fig:mr} shows the posterior mass--radius bands of all runs together with the NICER and GW170817 measurements.
All runs accommodate the data, and only the $c_0=-10$ band is visibly displaced towards larger radii.
The Bayesian evidences in Fig.~\ref{fig:trend} lead to the same conclusion.
The runs with $c_0=(-50.0,-40.85,-30.0)$ have $|\Delta\ln\mathcal{Z}|<0.3$ relative to the $c_0=-23$ run, whereas the $c_0=-10$ run lies $1.5$ to $1.8$ below these four runs in $\ln\mathcal{Z}$.
The four runs are therefore favored over the $c_0=-10$ run by Bayes factors of about $4.5$ to $6$.
This preference is mild and reflects both the data and the ease of satisfying the boundary condition, so the current multimessenger NS data do not reliably constrain $c_0$.
The differences between the runs discussed below thus reflect the pQCD boundary condition rather than a different quality of fit to the data.

\subsection{Bulk properties of neutron stars}
\begin{figure}
\centering
\includegraphics[width=\columnwidth]{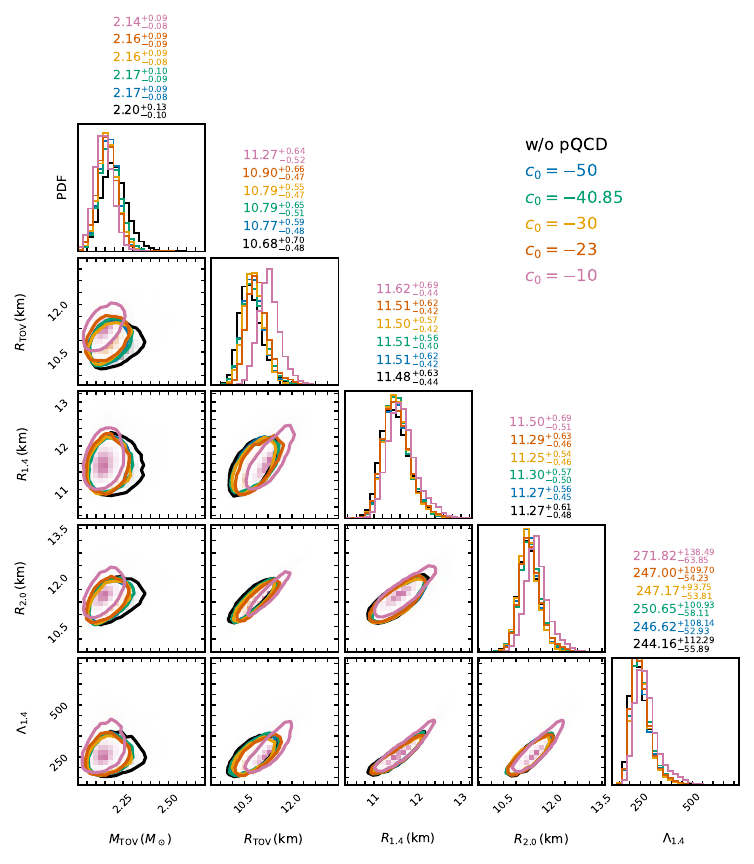}
\caption{Corner plot of the derived NS bulk properties ($M_{\rm TOV}$, $R_{\rm TOV}$, $R_{1.4}$, $R_{2.0}$, $\Lambda_{1.4}$) for the five fixed-$c_0$ runs and the w/o pQCD run. Contours enclose the $90\%$ credible regions, and the values above the diagonal panels are medians with $90\%$ credible intervals.}
\label{fig:metacorner}
\end{figure}

Figure~\ref{fig:metacorner} displays the joint posterior of the derived bulk properties.
The five fixed-$c_0$ runs map onto nearly identical contours, with the $c_0=-10$ run displaced in $R_{\rm TOV}$.
The w/o pQCD run yields $M_{\rm TOV}=2.20^{+0.13}_{-0.10}\,M_\odot$, and its other bulk properties agree with those of the fixed-$c_0$ runs.
The runs with $c_0=(-50.0,-40.85,-30.0,-23.0)$ agree with the w/o pQCD values within the $90\%$ credible intervals, with slightly narrower posteriors.
This weak dependence of the bulk observables on the high-density boundary is also seen in the unified EOS inference of \citet{2025PhRvD.112j3023F}.
Ref.~\cite{2024PhRvD.109d3052F}, in contrast, found that including pQCD information lowered $M_{\rm TOV}$ appreciably.
Our w/o pQCD run differs from that analysis in both the data and the EOS prior.
To estimate the effect of the data alone, Appendix~\ref{app:fan} repeats the w/o pQCD run with the NICER data set of Ref.~\cite{2024PhRvD.109d3052F}.
With these older data the posterior of $M_{\rm TOV}$ extends further towards large masses, leaving more room for a high-density boundary to trim it.
The weaker pQCD effect found here is therefore likely due in part to the updated NICER data.
 
Our $M_{\rm TOV}$ results overlap estimates from multimessenger EOS reconstruction~\cite{2024PhRvD.109d3052F, 2025PhRvD.112j3023F} and from modeling the GW170817 remnant~\cite{2020PhRvD.101f3029S, 2020ApJ...904..119F, 2026ApJ..1008..114C}.
The only exception could be $c_0=-10$.
There the maximum mass decreases slightly to $2.14\,M_\odot$, while the radii grow: $R_{\rm TOV}=11.27$\,km, i.e., about $0.4-0.6$\,km larger than in the other runs.
Correspondingly, the central density of the maximum-mass configuration drops from $\sim6.5-6.6\,n_{\rm s}$ in the other fixed-$c_0$ runs to $6.33\,n_{\rm s}$ (Sec.~\ref{sec:eos}).
The radius of the maximum-mass star, or more generally the radii of massive NSs, could therefore help to identify a relatively large $c_0$ such as $-10$~\cite{2024PhRvD.109h3037T}, if measured, for example, with the method proposed in Ref.~\cite{2024ApJ...960...67T}.
To see how the EOS changes locally in this run, we examine the sound speed at the stellar center in Sec.~\ref{sec:micro}.

\subsection{The reconstructed equation of state}\label{sec:eos}
\begin{figure}
\centering
\includegraphics[width=\columnwidth]{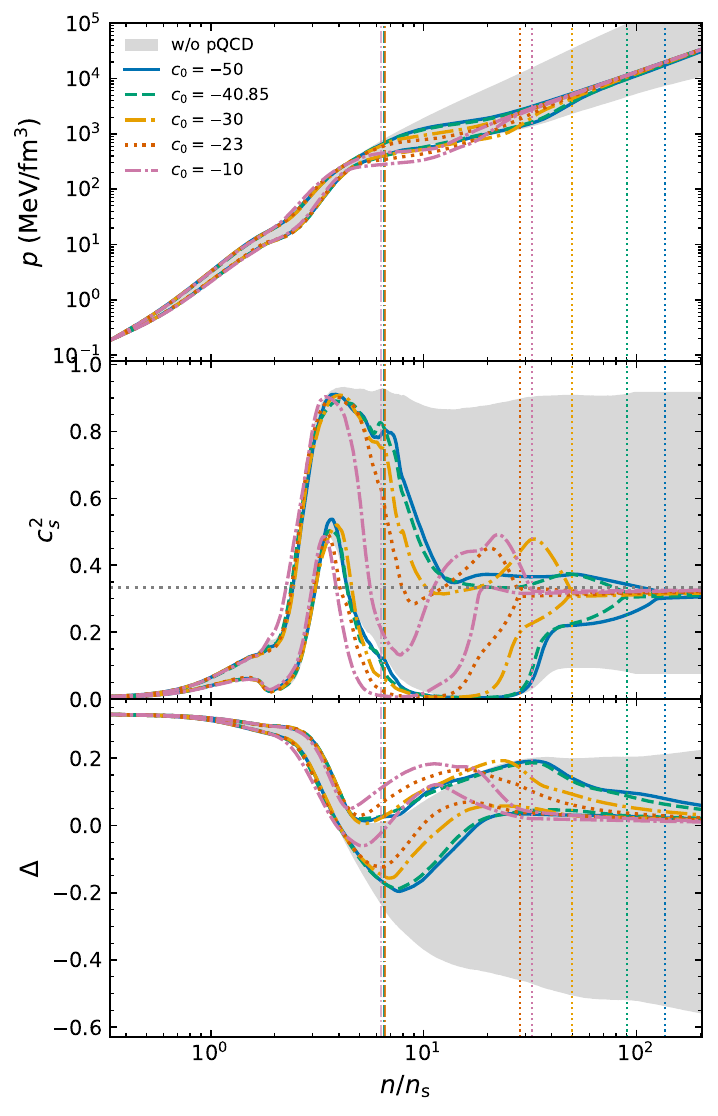}
\caption{Posterior $90\%$ credible bands of the pressure (top), the squared sound speed (middle), and the normalized trace anomaly $\Delta=1/3-p/\epsilon$ (bottom) as functions of $n/n_{\rm s}$, for the five candidate values of $c_0$ together with the w/o pQCD run. Vertical dash-dotted lines mark the median central density of the maximum-mass configuration and dotted lines the median matching density of each fixed-$c_0$ run (the w/o pQCD run has no matching point). The bands coincide below $\sim4\,n_{\rm s}$ and separate only in the high-density region, where the w/o pQCD band is essentially prior-dominated and the runs with $c_0=-23$ and especially $c_0=-10$ exhibit a clear softening.}
\label{fig:eos}
\end{figure}

Figure~\ref{fig:eos} shows the posterior $90\%$ bands of the pressure, the squared sound speed, and the normalized trace anomaly $\Delta=1/3-p/\epsilon$~\cite{2022PhRvL.129y2702F} as functions of density, for all runs.
Up to the highest densities probed by the $1.4\,M_\odot$ stars, the bands are essentially indistinguishable: the $1-4\,n_{\rm s}$ EOS is controlled by $\chi$EFT and by the astrophysical data, and none of the candidate values of $c_0$ disturbs it.
Differences appear only above $\sim4-5\,n_{\rm s}$, and even there they are modest for the three most negative values.
At these high densities the w/o pQCD band essentially returns the prior, because without the boundary condition the astrophysical data alone do not constrain the EOS there.
The w/o pQCD posterior of $c_{\rm s}^2$ at $100\,n_{\rm s}$ has a median of $0.48$ and a $90\%$ interval of $[0.08,0.92]$, close to the uniform prior on $[0.01,0.99]$.
The situation changes for $c_0=-23$ and, more strongly, for $c_0=-10$.
In these two runs the sound-speed band drops around $n_{\rm TOV}$, and the trace anomaly rises instead of approaching zero.
The GP hyperparameters are stable across the runs (Appendix~\ref{app:hyper}), so these differences are not caused by a drift of the EOS representation.

\begin{figure}
\centering
\includegraphics[width=\columnwidth]{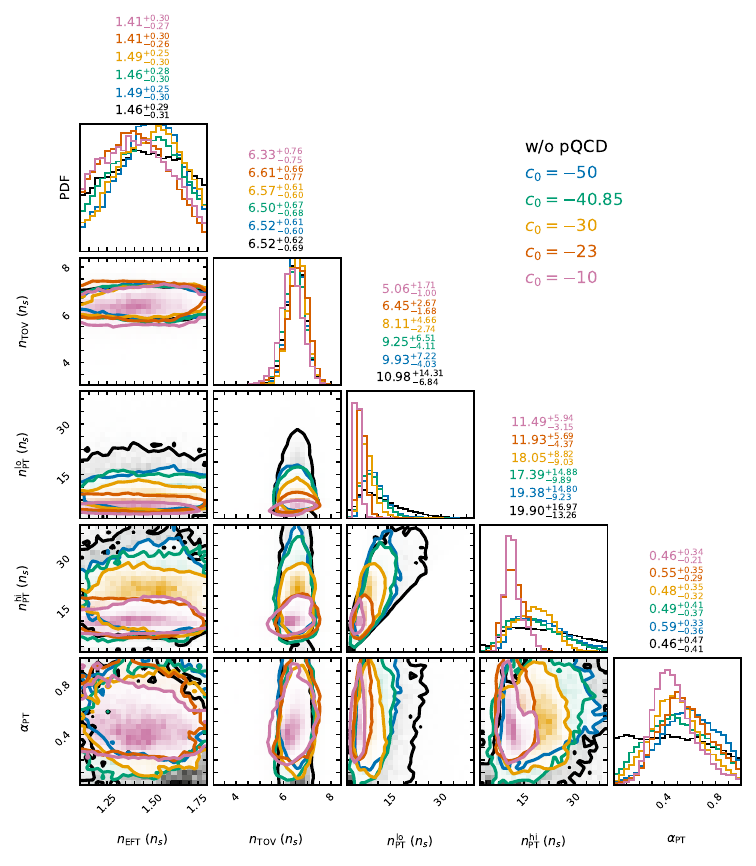}
\caption{Corner plot of the $\chi$EFT--GP matching density $n_{\rm EFT}$, the central density $n_{\rm TOV}$ of the maximum-mass star, and the phase-transition parameters $n_{\rm PT}^{\rm lo}$, $n_{\rm PT}^{\rm hi}$, and $\alpha_{\rm PT}$, for the five fixed-$c_0$ runs and the w/o pQCD run. Contours enclose the $90\%$ credible regions, and the values above the diagonal panels are medians with $90\%$ credible intervals.}
\label{fig:corr}
\end{figure}

Figure~\ref{fig:corr} shows the joint posterior of $n_{\rm EFT}$, $n_{\rm TOV}$, and the phase-transition parameters, which allows us to test whether the softening is driven by the optional Maxwell window.
The posterior of $n_{\rm EFT}$ is nearly the same in all runs, so the junction between $\chi$EFT and the GP is not affected by the high-density boundary condition.
The central density $n_{\rm TOV}$ lies at $\sim6.5-6.6\,n_{\rm s}$ in the fixed-$c_0$ runs except $c_0=-10$, for which it drops to $6.33\,n_{\rm s}$.
The Maxwell window is broad, with $n_{\rm PT}^{\rm hi}/n_{\rm s}\simeq11-20$ and a moderate mixing strength $\alpha_{\rm PT}\simeq0.5$.
For $c_0\le-30$ and the w/o pQCD run its lower edge lies at $n_{\rm PT}^{\rm lo}/n_{\rm s}\simeq8-11$, above $n_{\rm TOV}$.
For $c_0=-23$ and $-10$ the lower edge moves down to $n_{\rm PT}^{\rm lo}/n_{\rm s}\simeq5-6$, close to or even below $n_{\rm TOV}$, so that the window can overlap the cores of the heaviest stars.
This partial activation may contribute to the softening seen in those two runs.
For comparison, inferences with an explicit first-order transition also found posterior support for an onset near the central density of the heaviest stars~\cite{2024PhRvD.110g1502K, 2025PhRvD.112h3009T}.

\subsection{Microphysics at the central density of the maximum-mass star}\label{sec:micro}
\begin{figure}
\centering
\includegraphics[width=\columnwidth]{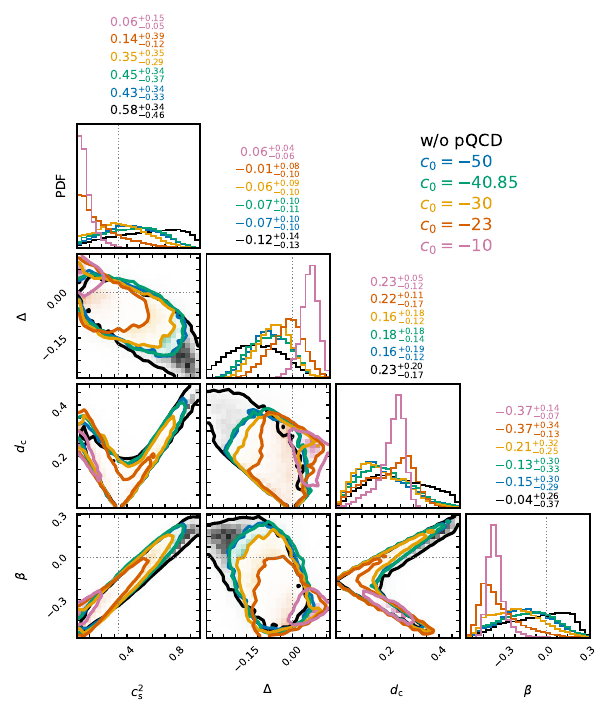}
\caption{Corner plot of the posterior distributions of $c_{\rm s}^2$, $\Delta$, $d_{\rm c}$, and $\beta$ at $n_{\rm TOV}$, for the five values of $c_0$ and the w/o pQCD run. The scan splits into a group of three runs ($c_0=-50.0$, $-40.85$, $-30.0$) that overlaps the w/o pQCD posterior, and a group of two ($c_0=-23$, $-10$) that is displaced towards small $c_{\rm s}^2$ and $\beta$.}
\label{fig:conformal}
\end{figure}

\begin{figure}
\centering
\includegraphics[width=\columnwidth]{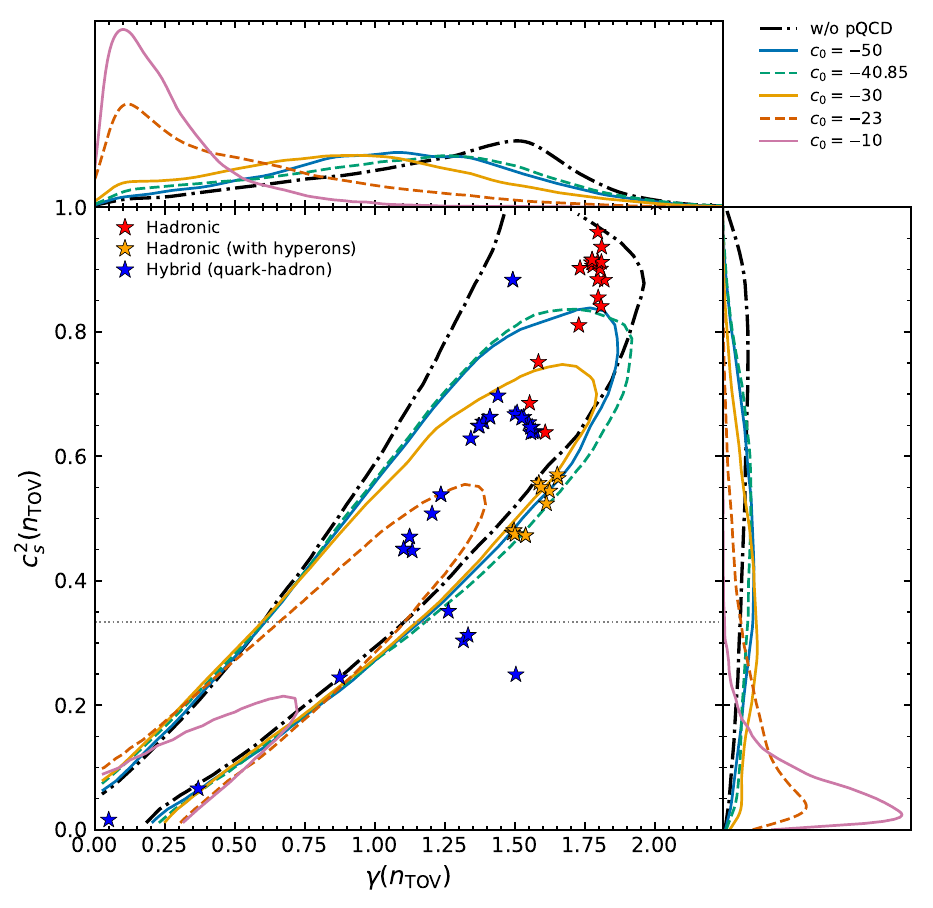}
\caption{Posterior $90\%$ credible contours in the plane of the polytropic index and the squared sound speed at $n_{\rm TOV}$, for the five values of $c_0$ and for the w/o pQCD run, with the marginal distributions shown in the side panels. Stars show the values predicted by a library of unified EOSs, filtered to satisfy the bulk constraints adopted here and separated into hadronic (red), hadronic with hyperons (orange), and hybrid quark--hadron (blue) models. The dotted horizontal line marks $c_{\rm s}^2=1/3$.}
\label{fig:gcs2}
\end{figure}

The most informative diagnostics are the dimensionless quantities evaluated at the central density of the maximum-mass configuration, $n_{\rm TOV}$, which is the highest density realized in stable NS matter.
We consider the polytropic index $\gamma={\rm d}\ln p/{\rm d}\ln\epsilon$~\cite{2020NatPh..16..907A}, the squared sound speed $c_{\rm s}^2$, the trace anomaly $\Delta$, the conformality measure $d_{\rm c}=\sqrt{\Delta^2+\Delta'^2}$ of Ref.~\cite{2023NatCo..14.8451A}, with $\Delta^{\prime}={\rm d}\Delta/{\rm d}\ln\epsilon$, and additionally the curvature $\beta$ of the energy per particle as proposed by \citet{2024PhRvD.109d1302M}.
Their posteriors are shown in Figs.~\ref{fig:conformal} and \ref{fig:gcs2}.
The posteriors of the runs with $c_0=-50.0$, $-40.85$, and $-30.0$ are close to each other and to that of the w/o pQCD run, and they are much broader than those of the $c_0=-23$ and $-10$ runs.
For these values of $c_0$ the boundary condition is too weak to exclude either a stiff or a soft core.

For $c_0=-23$ and $-10$ the posteriors are narrower and displaced towards soft matter.
For $c_0=-23$ we find $\gamma\simeq0.40$, $c_{\rm s}^2\simeq0.14$, $\Delta\simeq-0.01$, $d_{\rm c}\simeq0.22$, and $\beta\simeq-0.37$; for $c_0=-10$ the softening is more pronounced still, with $\gamma\simeq0.21$, $c_{\rm s}^2\simeq0.06$, $\Delta\simeq0.06$, $d_{\rm c}\simeq0.23$, and $\beta\simeq-0.37$.
In both runs the median of $d_{\rm c}$ lies slightly above the criteria $d_{\rm c}\le0.2$ adopted in Ref.~\cite{2023NatCo..14.8451A} for near-conformal matter.
The cores are therefore soft, but the posteriors do not establish that they are conformal.

Figure~\ref{fig:gcs2} places these numbers in context by comparing them with a library of unified EOSs, separated into purely hadronic models, hadronic models with hyperons, and hybrid models with a quark--hadron transition, all filtered to satisfy the same bulk constraints.
The broad posteriors of the runs with $c_0=-50.0$, $-40.85$, and $-30.0$ cover both the hadronic cluster and part of the hybrid region.
Their overlap with the hadronic cluster is consistent with Ref.~\cite{2026arXiv260301933M}, which found that, without a pQCD constraint, current nuclear and astrophysical data can be described by purely hadronic models.
The $c_0=-23$ and $-10$ posteriors, in contrast, concentrate in the low-$\gamma$, low-$c_{\rm s}^2$ corner populated by the hybrid EOSs.
This concentration is compatible with a first-order quark--hadron transition in the cores of the heaviest stars, and the lower edge of the Maxwell window indeed reaches $n_{\rm TOV}$ in these runs (Sec.~\ref{sec:eos}), although a smooth softening of the EOS cannot be excluded.

\subsection{Origin of the $c_0$ dependence}\label{sec:interpretation}
The results above show that the pQCD boundary condition constrains NS matter most strongly for $c_0=-23$ and $-10$, while for $c_0\le-30$ the posteriors approach those of the w/o pQCD run.
Two effects can account for this pattern.

The first is the location of the matching point.
For $c_0\le-23$, the $25\%$ criterion moves the matching point from $\mu_{\rm match}=2.33$\,GeV at $c_0=-23$ through $2.80$ and $3.43$\,GeV to $3.90$\,GeV at $c_0=-50$, and the matching density from $n_{\rm match}\simeq28\,n_{\rm s}$ to $\simeq135\,n_{\rm s}$.
The pQCD information must then be carried down to $n_{\rm TOV}\simeq6.5\,n_{\rm s}$ through a wider density window.
Causality, stability, and thermodynamic consistency bound the pressure difference that an EOS can accumulate between the two endpoints~\cite{2022PhRvL.128t2701K}, and a more distant high-density anchor leaves more freedom at stellar densities.
The w/o pQCD run is the limit in which no high-density information is imposed at all, and the runs with $c_0\le-30$ indeed lie close to it in both the bulk properties and the microscopic quantities at $n_{\rm TOV}$.

The second effect is the sign and size of the N$^3$LO term at the matching point, which becomes visible in the comparison of $c_0=-23$ with $c_0=-10$.
The two runs have nearly the same matching point ($\mu_{\rm match}=2.33$ and $2.38$\,GeV, $n_{\rm match}\simeq28$ and $32\,n_{\rm s}$), but the N$^3$LO term nearly vanishes for $c_0=-23$, whereas for $c_0=-10$ it raises the target pressure.
The $c_0=-10$ run is nevertheless the softer one at $n_{\rm TOV}$, with $c_{\rm s}^2\simeq0.06$ compared with $0.14$.
Since its slightly higher matching point alone would be expected to weaken the constraint, the stronger softening is most naturally attributed to the different target values $p_{\rm th}$ and $n_{\rm th}$ in Eq.~\eqref{eq:match}.
The value of $c_0$, and not only the location of the matching point, thus appears to affect the inferred core properties when the matching point lies within a few tens of $n_{\rm s}$.

\section{Summary and outlook}\label{sec:summary}
The published N$^3$LO pressure of massless three-flavor quark matter isolates the finite hard contribution in a single constant~\cite{2023PhRvL.131r1902G}. 
We fixed $c_0$ to five candidate values, matched the NS EOS to the massless N$^3$LO pQCD prediction, and propagated each choice through a joint Bayesian inference of dense matter based on $\chi$EFT, multimessenger NS data, and pQCD.
Our conclusions are the following.

First, the value $c_0=-23$ reproduces the results that we previously obtained with a wide $c_0$ prior~\cite{2026arXiv260603707T}, and the three more negative values $-30.0$, $-40.85$, and $-50.0$ give bulk properties that are close to one another and to those of the w/o pQCD run, which yields $M_{\rm TOV}=2.20^{+0.13}_{-0.10}\,M_\odot$.
The w/o pQCD run allows a slightly longer tail towards larger $M_{\rm TOV}$, which the pQCD boundary trims.
Apart from this, the pQCD boundary condition leaves only a small imprint on the stable NS sequence for these four values: the maximum mass stays at $\approx 2.17\,M_\odot$, the radius of a $1.4\,M_\odot$ star at $\approx 11.5$\,km, the tidal deformability at $\approx 250$, and the central density of the maximum-mass star at $\approx 6.5\,n_{\rm s}$.

Second, the value $c_0=-10$ is qualitatively different.
It softens the cores of the heaviest stars appreciably: $R_{\rm TOV}$ grows by about $0.4-0.6$\,km, $\Lambda_{1.4}$ grows to $\sim272$, the central density drops to $6.33\,n_{\rm s}$, and the microscopic diagnostics at $n_{\rm TOV}$ fall to $\gamma\simeq0.2$ and $c_{\rm s}^2\simeq0.06$, with a conformality measure $d_{\rm c}\simeq0.23$ that places the matter just above the near-conformal threshold of Ref.~\cite{2023NatCo..14.8451A}.
The core is soft but not clearly conformal, and its posterior moves into the region of the $\gamma-c_{\rm s}^2$ plane occupied by hybrid quark--hadron EOSs.
This run also has the lowest evidence of the scan: the other four runs are favored over it by Bayes factors of about $4.5$ to $6$, which is a mild rather than decisive preference.

Third, the transition between the two regimes appears to be closely tied to the matching chemical potential.
For $c_0\le-23$, $\mu_{\rm match}$ rises from $2.33$ to $3.90$\,GeV and $n_{\rm match}$ from $\simeq28$ to $\simeq135\,n_{\rm s}$ as $c_0$ becomes more negative.
The density interval over which the pQCD information must be transported down to NS densities lengthens, and the results approach those of the w/o pQCD run.
The near-equal matching points of $c_0=-23$ and $-10$ suggest that the value of $c_0$ also matters on its own when the matching point is close to NS densities.

If $c_0$ turns out to be close to $-40.85$, the corresponding run still accommodates both a very soft core and substantially larger values of $c_{\rm s}^2$ and $\gamma$.
Once a theoretical value of $c_0$, along with its uncertainty, becomes available, it can be incorporated into the inference by sampling $c_0$ jointly with the EOS parameters, as in Ref.~\cite{2026arXiv260603707T}, and the present scan provides benchmarks for interpreting the outcome.
On the observational side, more precise radius measurements for massive pulsars and additional tidal measurements from binary mergers will narrow the allowed EOS range at stellar densities~\cite{2020PhRvD.101l3007L, 2025SCPMA..6819503L}.
Combined with a first-principles determination of $c_0$, these developments will replace the conditional results of the present scan with a quantitative statement about the phase structure of dense matter.

\section{Data availability}
The post-processed posteriors  are available from the authors upon reasonable request. The observational inputs are publicly available from their original sources, including the NICER mass--radius posteriors~\cite{2024ApJ...961...62V, 2024ApJ...974..294S, 2024ApJ...971L..20C, 2025ApJ...995...60M} and the GW170817 tidal-deformability information~\cite{2020MNRAS.499.5972H, 2019PhRvX...9a1001A}.
The low-density EOS realizations follow the prescription in Ref.~\cite{2026arXiv260603707T}, based on the $\chi$EFT calculations of Ref.~\cite{2019PhRvL.122d2501D}.

\begin{acknowledgments}
This work is supported by the National Natural Science Foundation of China under Grants No.~12588101, No.~12233011, and No.~12303056, the Project for Young Scientists in Basic Research (No.~YSBR-088) of the Chinese Academy of Sciences, and the Postdoctoral Fellowship Program of China Postdoctoral Science Foundation (GZC20241915).
\end{acknowledgments}

\appendix

\section{Stability of the GP hyperparameters}\label{app:hyper}
\begin{figure}
\centering
\includegraphics[width=\columnwidth]{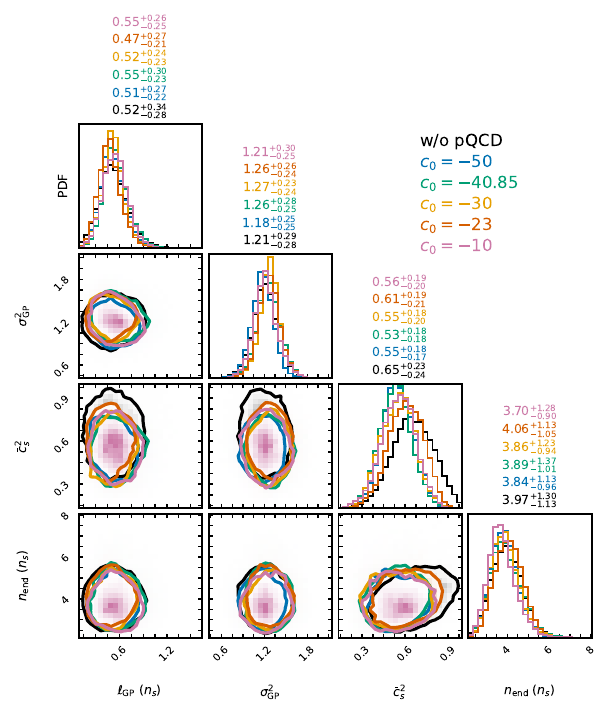}
\caption{Corner plot of the GP hyperparameters $\ell_{\rm GP}$, $\sigma^2_{\rm GP}$, $\bar c_{\rm s}^2$, and $n_{\rm end}$ for the five fixed-$c_0$ runs and the w/o pQCD run. The posteriors are very similar across the scan, confirming that the EOS representation is held fixed and that the differences between runs are driven by the boundary condition.}
\label{fig:hyper}
\end{figure}

Because the scan is intended to isolate the effect of $c_0$, it is important to verify that the EOS representation itself does not drift between the runs. 
Figure~\ref{fig:hyper} shows the posteriors of the four GP hyperparameters. 
They are stable across the scan: $\ell_{\rm GP}/n_{\rm s}=0.47-0.55$, $\sigma^2_{\rm GP}=1.18-1.27$, $\bar c_{\rm s}^2=0.53-0.65$, and $n_{\rm end}/n_{\rm s}=3.7-4.1$.
The data therefore prefer the same correlation length, the same amplitude, and the same transition density in all runs, and the differences reported in Sec.~\ref{sec:results} cannot be attributed to a change in the GP hyperparameters.

\section{Impact of the NICER data set}\label{app:fan}
\begin{figure}
\centering
\includegraphics[width=\columnwidth]{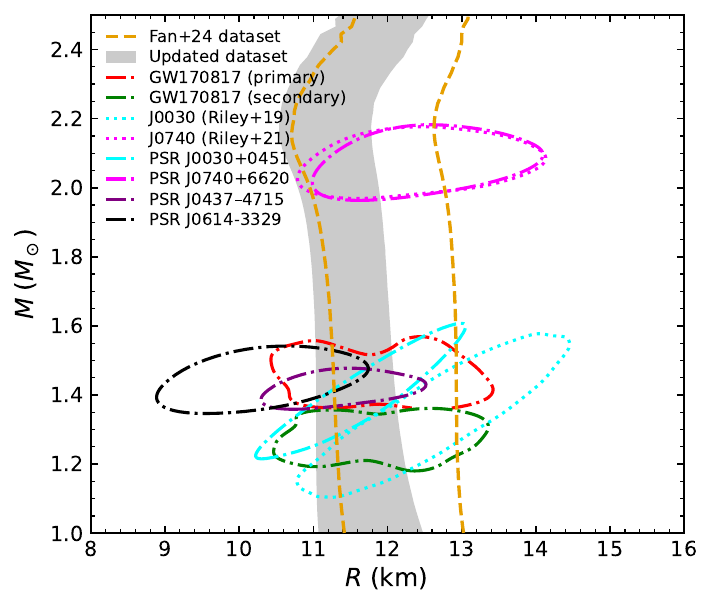}
\caption{Posterior mass--radius bands ($90\%$ credible intervals) of the w/o pQCD run with the updated NICER data set used in this work and with the older data set of Ref.~\cite{2024PhRvD.109d3052F}.}
\label{fig:fan_mr}
\end{figure}

\citet{2024PhRvD.109d3052F} found that pQCD information has a strong effect on $M_{\rm TOV}$, whereas in our analysis the effect is weaker (Sec.~\ref{sec:results}).
That analysis used the NICER results for PSR J0030+0451~\cite{2019ApJ...887L..21R} and PSR J0740+6620~\cite{2021ApJ...918L..27R}, while we use the updated analyses of these two pulsars together with PSR J0437$-$4715 and PSR J0614$-$3329.
To isolate the effect of this change, we repeat the w/o pQCD run with the NICER data set of Ref.~\cite{2024PhRvD.109d3052F} and keep the EOS representation, the priors, the remaining likelihood terms, and the sampling settings unchanged.
We refer to the two runs by their data sets, old and updated.
This comparison tests only the data; it does not reproduce the EOS model of Ref.~\cite{2024PhRvD.109d3052F}.

\begin{figure}
\centering
\includegraphics[width=\columnwidth]{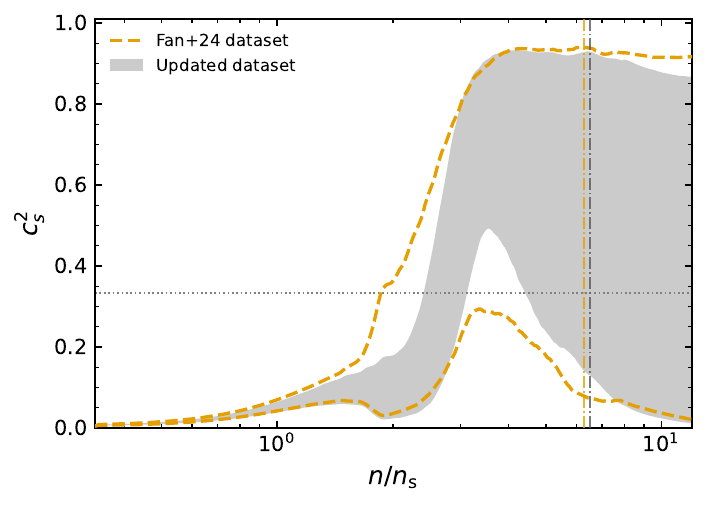}
\caption{Posterior $90\%$ credible bands of the squared sound speed for the two w/o pQCD runs of Fig.~\ref{fig:fan_mr}. The dotted horizontal line marks $c_{\rm s}^2=1/3$.}
\label{fig:fan_cs2}
\end{figure}
Figure~\ref{fig:fan_mr} compares the mass--radius posteriors.
The band obtained with the old data set is wider and shifted towards larger radii.
The updated analyses and the two additional pulsars favor smaller radii and narrow the band.
Figure~\ref{fig:fan_cs2} shows the corresponding squared sound speed.
The old data set gives a wider band, and its lower edge stays below the conformal value $1/3$ at all densities.
With the updated data set the lower edge exceeds $1/3$ at $n/n_{\rm s}\simeq3$ to $4.5$, so these data require, at $90\%$ credibility, the sound speed to exceed the conformal value at stellar densities.

\begin{figure}
\centering
\includegraphics[width=\columnwidth]{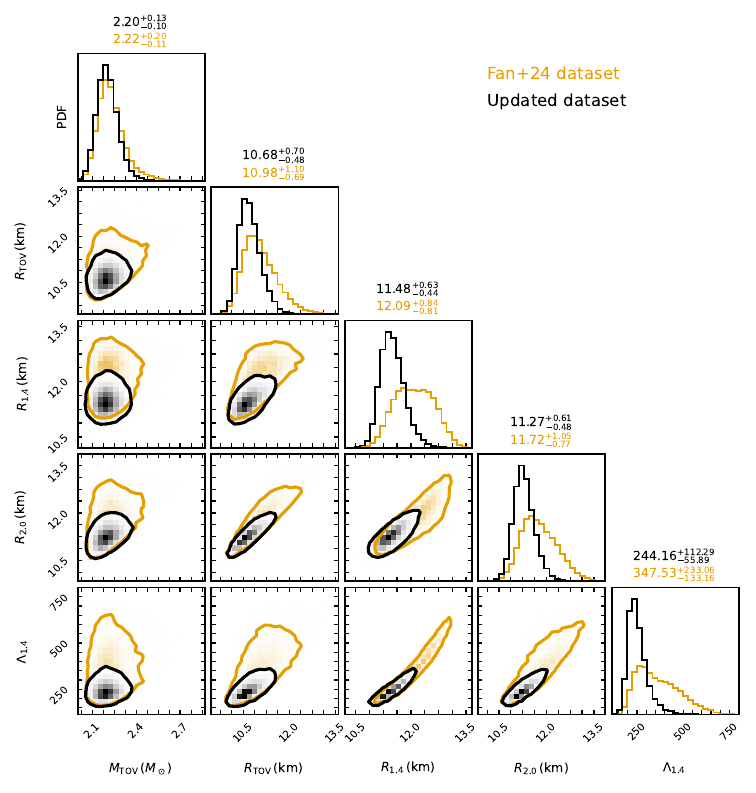}
\caption{Corner plot of the bulk properties for the two w/o pQCD runs of Fig.~\ref{fig:fan_mr}. Contours enclose the $90\%$ credible regions and the values above the diagonal panels are medians with $90\%$ credible intervals.}
\label{fig:fan_meta}
\end{figure}
Figure~\ref{fig:fan_meta} compares the bulk properties.
With the old data set we obtain $M_{\rm TOV}=2.22^{+0.20}_{-0.11}\,M_\odot$, $R_{\rm TOV}=10.98$\,km, $R_{1.4}=12.09$\,km, $R_{2.0}=11.72$\,km, and $\Lambda_{1.4}=348$, compared with $M_{\rm TOV}=2.20^{+0.13}_{-0.10}\,M_\odot$, $R_{\rm TOV}=10.68$\,km, $R_{1.4}=11.48$\,km, $R_{2.0}=11.27$\,km, and $\Lambda_{1.4}=244$ with the updated data set.
The medians of $M_{\rm TOV}$ are similar, but the upper error decreases from $0.20$ to $0.13\,M_\odot$.
The old data set thus allows a longer tail towards large maximum masses, which a high-density boundary can remove.
This is consistent with the stronger pQCD effect on $M_{\rm TOV}$ reported in Ref.~\cite{2024PhRvD.109d3052F}.

\bibliographystyle{apsrev4-2}
\bibliography{refs.bib}

\end{document}